\documentclass[aps,prb,twocolumn,superscriptaddress,
               longbibliography,floatfix]{revtex4-2}

\usepackage{amsmath,amssymb,bm}
\usepackage{graphicx}
\usepackage{dcolumn}
\usepackage{xcolor}
\usepackage{hyperref}
\usepackage[utf8]{inputenc}
\usepackage{textcomp}
\newcommand{\tc}{t_c}
\newcommand{\Del}{\Delta}
\newcommand{\Dt}{\tilde{\Delta}}
\newcommand{\ph}{\varphi}
\newcommand{\Egs}{E_{\mathrm{gs}}}
\newcommand{\Egap}{E_{\mathrm{gap}}}
\newcommand{\R}{\mathcal{R}}
\newcommand{\D}{\mathcal{D}}
\newcommand{\Ttwo}{\mathbb{T}^2}
\newcommand{\hc}{\mathrm{H.c.}}
\graphicspath{{figures/}}
\begin{document}

\title{The Andreev molecule in superconducting phase torus space}

\author{Rosa Lopez}
\email{rosa@ifisc.uib-csic.es}
\affiliation{Instituto de F\'{i}sica Interdisciplinar y Sistemas
Complejos, IFISC (CSIC-UIB), Campus Universitat de les Illes Balears,
E-07122 Palma de Mallorca, Spain}

\author{Kun Woo Kim}
\affiliation{Department of Physics, Chung-Ang University,
Seoul, Republic of Korea}

\date{\today}

\begin{abstract}
We present the four-terminal double-quantum-dot model for the Andreev
molecule in which each dot couples independently to its own pair of
superconductors, defining, in a minimal phase configuration of its
three gauge-invariant phases, a
two-dimensional synthetic phase torus $\Ttwo$. The  Andreev bound state spectrum yields a robust
avoided crossing for generic $(\ph_1,\ph_2)$, a linear $0$--$\pi$
boundary $\varepsilon^*(\tc)=\tc$ in $(\tc,\varepsilon)$ space, and
non-factorizable current-phase surfaces $I_k(\ph_1,\ph_2)$ encoding
Andreev molecular hybridisation. Along the symmetry line
$\ph_1=\ph_2$ the two branches remain degenerate for both resonant
and opposite-detuned dots, as enforced by distinct microscopic
symmetries. The nonlocal Josephson transconductance
$G_{12}$ serves as a background-free lock-in probe of
interdot coupling, peaking near $(\pi,\pi)$ where the ABS gap is
minimised. The current vector field on $\Ttwo$ reveals two vortices
and two anti-vortices pinned by time-reversal symmetry, while the
parity boundary appears as a divergence of $G_{12}$ directly
observable in gate-tunable mesoscopic Josephson platforms.
\end{abstract}

\maketitle

\section{Introduction}
\label{sec:intro}

The Josephson effect~\cite{Josephson1962} and Andreev
reflection~\cite{Andreev1964} together underpin the coherent
transport of Cooper pairs at normal-metal--superconductor interfaces.
Their interplay generates subgap Andreev bound states (ABS), discrete
coherent superpositions of electron- and hole-like quasiparticles
that carry the Josephson current through the
junction~\cite{Beenakker1991,Furusaki1991}. The phase difference
$\ph$ acts as a knob that continuously tunes the ABS energies, and
the resulting current-phase relation encodes the full scattering
matrix of the weak link~\cite{Beenakker1997}. ABS spectroscopy has
been demonstrated in atomic contacts~\cite{Janvier2015}, carbon
nanotubes~\cite{Pillet2010}, semiconducting
nanowires~\cite{Chang2013,Lee2014,Hays2017,Woerkom2016,Deng2016},
and two-dimensional electron
gases~\cite{Fornieri2019,Ren2019,Bretheau2016}, establishing it as a
key diagnostic of mesoscopic superconducting
circuits~\cite{Prada2019,Sauls2018}.

Replacing the weak link by a quantum dot enriches the phenomenology.
Microwave spectroscopy gives direct access to the ABS energy as a
function of
phase~\cite{Janvier2015,Tosi2019,Hays2017,Zellekens2021,Hinderling2022},
and extending to a serially coupled double quantum dot (DQD) adds new
channels for Cooper-pair transport. Interdot tunnelling $\tc$
hybridises the single-dot ABS into bonding and antibonding Andreev
molecular
states~\cite{Su2017,EstradaSaldana2018,Matsuo2023,Coraiola2023},
while the DQD simultaneously acts as a Cooper-pair
splitter~\cite{Recher2001,Lesovik2001,Bouchiat2003}. A pair entering
from one superconductor can split nonlocally, with one electron
tunnelling to each dot, a superconducting EPR source demonstrated
experimentally in carbon nanotube and InAs
devices~\cite{Hofstetter2009,Herrmann2010,Schindele2012}. The
competition between interdot exchange, two-impurity Kondo
physics~\cite{Lopez2002,Zitko2015,EstradaSaldana2020}, and superconducting pairing
has revealed correlated $0$--$\pi$ transitions and novel $0'$ and
$\pi'$ phases~\cite{PhysRevLett.129.207701}, as well as SU(4) Kondo
physics~\cite{Andersen2011,Brunetti2013,Deacon2015}.

The Andreev molecule formed by two proximitised dots entangled via a
shared superconducting electrode was introduced in the context of
nonlocal Josephson
effects~\cite{Pillet2019,Eldridge2010}. Andreev molecules have since
been realised experimentally in nanowire double quantum dots and in
coupled planar Josephson junctions, demonstrating phase-tunable ABS
spectra, nonlocal supercurrents, and remote modulation of the critical
current~\cite{Su2017,EstradaSaldana2018,Matsuo2023,Haxell2023,
Coraiola2023}. In all those
geometries, however, the two dots share superconducting contacts or
are controlled by a single independent phase difference, so they do
not provide fully independent phase control over each dot. The
configuration in which each dot couples to its own dedicated pair of
superconducting leads, making the device a genuine four-terminal
junction in which each dot has its own independently tunable phase
difference, has so far been
considered only theoretically~\cite{Teshler2023}, with a focus on the
Chern numbers of the ground state and the associated quantised
transconductance, and its systematic
analysis on the synthetic phase torus $\Ttwo=[0,2\pi)^2$ is the
subject of the present paper.

\begin{figure}[tb]
  \begin{minipage}[c]{0.495\columnwidth}\centering
  \includegraphics[height=0.99\linewidth,angle=-90]{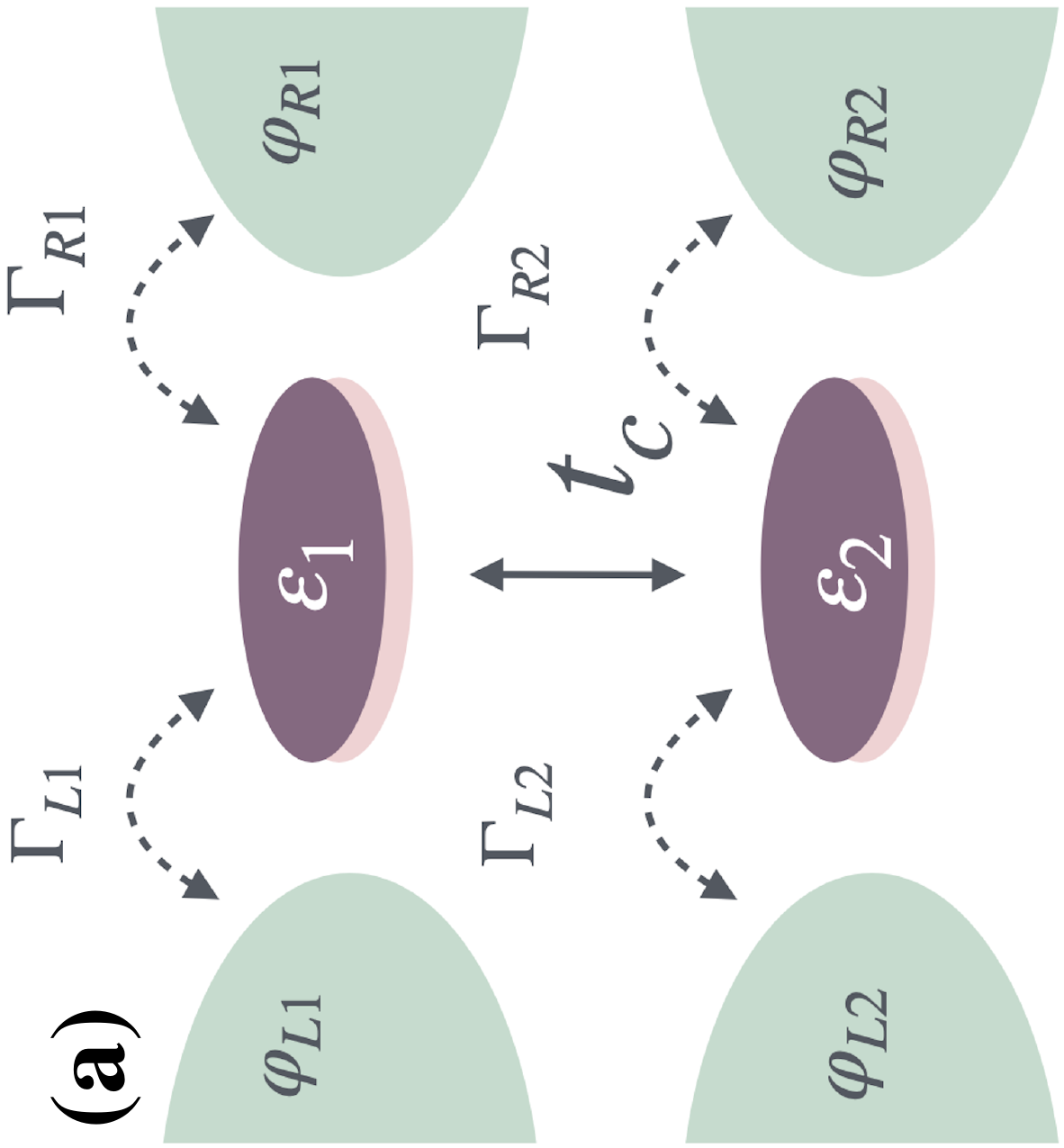}
  \end{minipage}\hfill
  \begin{minipage}[c]{0.495\columnwidth}\centering
  \includegraphics[width=\linewidth]{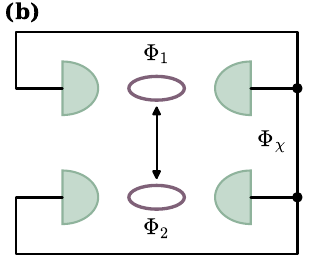}
  \end{minipage}
  \caption{Serial double quantum dot coupled to four independent superconducting
  leads. Dot $i$ hybridises with its own lead pair $(L_i,R_i)$ via
  $\Gamma_{Li},\Gamma_{Ri}$, and is gated by $\varepsilon_i$.
  Interdot hopping $\tc$ forms the Andreev molecule. The two
  junction phase differences $\ph_{1,2}=\ph_{Li}-\ph_{Ri}$ define
  the synthetic torus $\Ttwo=[0,2\pi)^2$. (b) Circuit that fixes the
  three gauge-invariant phases. The fluxes $\Phi_1$ and $\Phi_2$ set
  $\ph_1$ and $\ph_2$, and the flux $\Phi_\chi$ through the loop that
  joins $R_1$ and $R_2$ across the interdot link sets
  $\chi=2\pi\Phi_\chi/\Phi_0$. The main text corresponds to
  $\Phi_\chi=0$.}
  \label{fig:device}
\end{figure}

The broader setting is the use of multiterminal Josephson junctions
(MTJJs) as synthetic-dimension simulators, where the $N-1$
independent phase differences of an $N$-terminal junction play the
role of quasi-momenta on a synthetic Brillouin zone, endowing the ABS
bands with geometric and topological
structure~\cite{Riwar2016,vanHeck2014,Meyer2017}. This analogy has
enabled predictions of quantised
transconductance~\cite{Eriksson2017,Strambini2016}, Weyl
singularities~\cite{YokoyamaNazarov2015}, and Weyl physics in three-
and four-terminal
geometries~\cite{Fatemi2021}.

In this paper we study the even-parity singlet sector of a
four-terminal series DQD [see Fig.~\ref{fig:device} for
an illustration of the device] in which each dot
couples independently to its own pair of $s$-wave superconductors.
The two phase differences $\ph_1=\ph_{L1}-\ph_{R1}$
and $\ph_2=\ph_{L2}-\ph_{R2}$ span a
two-dimensional synthetic torus $\Ttwo=[0,2\pi)^2$, and we obtain
the complete subgap ABS spectrum in exact closed form within the
large-gap limit. Working analytically throughout, we characterise the
robust avoided crossing, the gate-controlled $0$--$\pi$ parity
boundary, the non-factorizable Josephson currents, and the nonlocal
transconductance as a lock-in probe of hybridisation, together with
the vortex topology on the torus. The role of the third
gauge-invariant phase of the device is discussed in
Appendix~\ref{app:chi}.

The paper is organised as follows. Section~\ref{sec:model} introduces
the Hamiltonian and the large-gap effective description.
Section~\ref{sec:spectrum} derives the exact ABS spectrum, classifies
the three detuning regimes, and establishes the $0$--$\pi$ phase
boundary. Section~\ref{sec:transport} derives the Josephson currents,
nonlocal transconductance, and current vector field topology.
Section~\ref{sec:conclusions} presents our conclusions.
Appendix~\ref{app:secular} details the secular equation derivation.

\section{Model and effective Hamiltonian}
\label{sec:model}

The system consists of a series DQD in which each dot $i=1,2$ is
tunnel-coupled to its own pair of independent superconducting leads,
forming a four-terminal MTJJ. The full non-interacting Hamiltonian is
\begin{equation}
  H = H_{\mathrm{DQD}} + \sum_{\alpha} H_{S_\alpha} + H_T,
  \label{eq:Htot}
\end{equation}
where the DQD Hamiltonian is
\begin{equation}
  H_{\mathrm{DQD}}
  = \sum_{i,\sigma}\varepsilon_i\,d_{i\sigma}^\dagger d_{i\sigma}
  + \tc\sum_\sigma\!\bigl(d_{1\sigma}^\dagger d_{2\sigma}+\hc\bigr),
  \label{eq:HDQD}
\end{equation}
with $d_{i\sigma}^\dagger$ the fermionic creation operator for spin
$\sigma\in\{\uparrow,\downarrow\}$ in dot $i$ and $\varepsilon_i$
the onsite energy. The real hopping amplitude $\tc$ connects the two
dots \cite{notaA}. Dot~1 is coupled solely to $(L_1,R_1)$ and dot~2 to
$(L_2,R_2)$, and the two dots are bridged by a normal, gate-controlled
interdot tunnelling element, as in serial-DQD Cooper-pair
splitters~\cite{Hofstetter2009,Herrmann2010,Schindele2012}. In general,
such a four-terminal device possesses, besides the two junction phase
differences, a third gauge-invariant phase
$\chi=\ph_{R1}-\ph_{R2}-2\arg\tc$, which is controlled by the flux
through the loop linking the two junctions across the interdot link.
Indeed, by a gauge transformation, a phase difference between the
right leads is equivalent to a complex interdot hopping. The phase
$\chi$ is fixed externally when the two right leads belong to one
superconducting loop that encloses the interdot link, as sketched in
Fig.~\ref{fig:device}(b), since the phase drops across a multiterminal
junction are set by the circuit in which it is
embedded~\cite{MatuteCanadas2024}. For a loop of negligible
inductance, fluxoid quantisation gives $\chi=2\pi\Phi_\chi/\Phi_0$, and in phase space the
device then behaves as a three-terminal junction, although the four
contacts remain spatially distinct. Without such a loop $\chi$ is not
fixed and relaxes to the value that minimises the ground-state energy,
where the current between the dots vanishes
(Appendix~\ref{app:chi}). The full
three-dimensional phase space and its topological properties have
been studied for this device~\cite{Teshler2023} and for related
multiterminal junctions~\cite{Riwar2016,vanHeck2014,Meyer2017}. Our focus here is
different, since we are interested in the tunability of the Andreev
bound states of one dot by the superconducting phase applied to the
other. The minimal phase configuration for this purpose is obtained
by taking $\tc$ real and zero flux, which corresponds to $\chi=0$
and is adopted in the main text. This
configuration retains one independent phase difference per dot, which
is all that is needed to control the Andreev spectrum of each dot and
to study how the interdot hybridisation transfers this control from
one dot to the other. This minimal design already exhibits
phase-tunable Andreev molecular states, a gate-controlled $0$--$\pi$
boundary and a purely nonlocal Josephson response.
Each $s$-wave BCS terminal $\alpha\in\{L_1,R_1,L_2,R_2\}$
contributes
\begin{equation}
  H_{S_\alpha}
  = \sum_{k,\sigma}\xi_{k\alpha}c_{k\sigma\alpha}^\dagger c_{k\sigma\alpha}
  + \sum_k\!\Bigl(
      \Del\,e^{i\ph_\alpha}
      c_{k\uparrow\alpha}^\dagger c_{-k\downarrow\alpha}^\dagger
      +\hc\Bigr),
  \label{eq:HSalpha}
\end{equation}
with a common gap $\Del$ and macroscopic phase $\ph_\alpha$, defining
the independent phase differences $\ph_i=\ph_{Li}-\ph_{Ri}$.
The lead-dot tunnelling Hamiltonian $H_T=\sum_{\alpha,k,\sigma}
t_\alpha d_{i\sigma}^\dagger c_{k\sigma\alpha}+\hc$ yields
hybridisation widths $\Gamma_\alpha=2\pi|t_\alpha|^2\rho_{\alpha0}$,
with $\rho_{\alpha0}$ the normal-state density of states of lead
$\alpha$ at the Fermi level, in the wide-band limit.

Integrating out the fermionic leads in the large-gap limit
$\Del\gg\Gamma_{\alpha i},\tc,|\varepsilon_i|$, the retarded
self-energy from lead $\alpha_i$ on dot $i$ simplifies at
$\Del\to\infty$ to a frequency-independent, purely off-diagonal form
in Nambu space~\cite{Rozhkov2000}:
\begin{equation}
  \hat{\Sigma}^r_{\alpha i}\big|_{\Del\to\infty}
  = -\begin{pmatrix} 0 & \Gamma_{\alpha i}e^{i\varphi_{\alpha i}} \\
                     \Gamma_{\alpha i}e^{-i\varphi_{\alpha i}} & 0
    \end{pmatrix}
  \equiv -\hat{\Gamma}_{\alpha i}.
  \label{eq:selfenergy}
\end{equation}
The total self-energy per dot is
$\hat\Sigma_i=\hat\Gamma_{Li}+\hat\Gamma_{Ri}$,
with induced complex pairing
\begin{equation}
  \Dt_i(\ph_i) = \Gamma_{Li}e^{i\ph_i}+\Gamma_{Ri}.
  \label{eq:Deltai}
\end{equation}
For symmetric coupling $\Gamma\equiv\Gamma_{Li}=\Gamma_{Ri}$,
$|\Dt_i|=2\Gamma|\cos(\ph_i/2)|$, which vanishes at $\ph_i=\pi$.

We stress that Eq.~\eqref{eq:selfenergy} eliminates
only the quasiparticle continuum of each dot's own, independent lead
pair. The right leads belong to the same superconducting loop, so
they share a common superconducting phase, but their contacts to the
two dots are taken to be separated by more than the superconducting
coherence length, beyond which nonlocal processes through the
superconductor are suppressed~\cite{Falci2001,Recher2001}. Because
each dot is coupled to its own contact region,
this atomic-limit reduction discards no lead-mediated correlation
between them. The sole channel connecting the two dots is the
explicit interdot hopping $\tc$, retained here without approximation.
This differs structurally from double- and multiple-quantum-dot
geometries coupled to a single, common superconducting lead, where
the atomic limit was recently shown to fail qualitatively, missing an
unconventional triplet ground state stabilised by lead-mediated
correlations that are absent in our device \cite{Zalom2024,obok2025}.

The full $4\times4$ inverse retarded Green's function in the Nambu
basis $\hat\Psi^\dagger=(d_{1\uparrow},d_{1\downarrow}^\dagger,
d_{2\uparrow},d_{2\downarrow}^\dagger)$ reads
\begin{equation}
  \hat G_{12}^r(E)^{-1}
  = \begin{pmatrix}
      \hat A_1(E,\varphi_i) & -\tc\hat\tau_z \\
      -\tc\hat\tau_z        & \hat A_2(E,\varphi_i)
    \end{pmatrix},
  \label{eq:G12inv}
\end{equation}
with $2\times2$ diagonal blocks
\begin{equation}
  \hat A_i(E,\varphi_i)
  = \begin{pmatrix}
      \varepsilon_i-E      & -\Dt_i(\varphi_i) \\
      -\Dt_i^*(\varphi_i) & -(\varepsilon_i+E)
    \end{pmatrix}.
  \label{eq:Ai}
\end{equation}
The ABS are the real-frequency poles of $\hat G_{12}^r$ at
$|\omega|<\Del$. Particle--hole symmetry
$\mathcal{C}=\hat\tau_x\mathcal{K}$ guarantees a paired spectrum
$\{E_n,-E_n\}$, leaving two independent positive branches.

\section{Exact ABS spectrum}
\label{sec:spectrum}
The ABS energies $E_\pm(\ph_1,\ph_2)$ are the real zeros of
$\det[\hat{G}_{12}^r(E)^{-1}]=0$ satisfying $|E|<\Del$.
Evaluating this determinant via the Schur complement of
Eq.~\eqref{eq:G12inv}, with the explicit form of
$\hat\tau_z\hat{A}_1^{-1}\hat\tau_z$ derived in
Appendix~\ref{app:secular}, yields the secular equation
\begin{equation}
  \lambda_1(E)\,\lambda_2(E)
  - 2\tc^2\bigl[E^2 - \R(\ph_1,\ph_2) + \varepsilon_1\varepsilon_2\bigr]
  + \tc^4 = 0,
  \label{eq:secular}
\end{equation}
where $\lambda_i(E)=E^2-\varepsilon_i^2-|\Dt_i|^2$ and
\begin{align}
  \R(\ph_1,\ph_2) &= \Gamma_{L1}\Gamma_{L2}\cos(\ph_1-\ph_2)
  + \Gamma_{R1}\Gamma_{L2}\cos\ph_2 \notag \\
  &\quad + \Gamma_{R1}\Gamma_{R2} + \Gamma_{L1}\Gamma_{R2}\cos\ph_1
  \label{eq:R}
\end{align}
is the cross-phase coupling between the two dots and all four
superconducting terminals. Particle--hole symmetry forces the secular
polynomial to depend on $E^2$ alone, so it reduces to the quadratic
\begin{equation}
  z^2-B(\ph_1,\ph_2)\,z+C(\ph_1,\ph_2)=0
  \label{eq:quadratic}
\end{equation}
in $z=E^2$, with
$B=(\varepsilon_1^2+D_1)+(\varepsilon_2^2+D_2)+2\tc^2$ and
$C=(\varepsilon_1^2+D_1)(\varepsilon_2^2+D_2)+2\tc^2
[\R-\varepsilon_1\varepsilon_2]+\tc^4$, where
$D_i=|\Dt_i(\ph_i)|^2$. The two positive-energy ABS branches are
\begin{equation}
  2E_\pm^2(\ph_1,\ph_2) = B\pm\sqrt{B^2-4C}.
  \label{eq:Epm_general}
\end{equation}
The discriminant $B^2-4C$ controls the bonding--antibonding splitting
and determines where the two ABS branches become degenerate. Three
qualitatively distinct regimes emerge depending on the dot gate voltages.

When $\varepsilon_1=\varepsilon_2=0$ (resonant dots),
Eq.~\eqref{eq:Epm_general} reduces to
$2E_\pm^2=D_1+D_2+2\tc^2\pm\sqrt{\D}$, with
$\D=(D_1-D_2)^2+4\tc^2(D_1+D_2-2\R)\geq0$ since
$D_1+D_2-2\R=|\Dt_1-\Dt_2|^2\geq0$~\cite{Teshler2023}.
For symmetric couplings at $\ph_1=\ph_2\equiv\ph$, one has
$D_1=D_2\equiv D(\ph)$ and $\R=D(\ph)$, so $\D(\ph,\ph)=0$ for all
$\tc$. Both branches are therefore exactly degenerate along the diagonal,
\begin{equation}
  E_+(\ph,\ph)=E_-(\ph,\ph), \qquad \varepsilon_1=\varepsilon_2=0.
  \label{eq:diag_zero}
\end{equation}
Two identical dots at equal superconducting phase experience the same
induced pairing, leaving no mechanism for $\tc$ to split the bonding
and antibonding states.

When both dot levels are equal but nonzero,
$\varepsilon_1=\varepsilon_2=\varepsilon\neq0$, the discriminant
acquires a strictly positive additional term,
\begin{equation}
  B^2-4C = (D_1-D_2)^2+4\tc^2(D_1+D_2-2\R)+16\tc^2\varepsilon^2>0,
  \label{eq:disc_equal}
\end{equation}
everywhere on $\Ttwo$ for any $\varepsilon\neq0$. Equal nonzero gate
voltages completely remove the symmetry-protected degeneracy. The ABS
branches are split throughout the torus.

For opposite detuning, $\varepsilon_1=-\varepsilon_2=\varepsilon$,
the discriminant is formally identical to the resonant case, and on
the diagonal with symmetric couplings the secular quadratic collapses to a perfect square, giving
\begin{equation}
  E_+(\ph,\ph)=E_-(\ph,\ph)=\sqrt{\varepsilon^2+D(\ph)+\tc^2}.
  \label{eq:diag_opposite}
\end{equation}
This degeneracy is distinct in origin from Eq.~\eqref{eq:diag_zero}.
It arises from a particle--hole antisymmetry between the two dots
rather than from dot equivalence. Both mechanisms pin an exact nodal
line to the same diagonal of $\Ttwo$, but through distinct
microscopic symmetries. Both nodal lines are specific to $\chi=0$ and
shrink to isolated points at finite flux (Appendix~\ref{app:chi}).

\begin{figure*}[t]
  \centering
  \includegraphics[width=\textwidth]{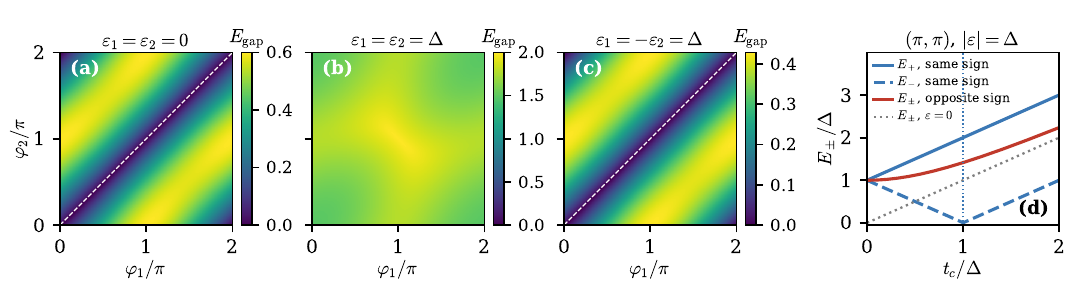}
  \caption{Andreev bound  gap $E_{\rm gap}=(E_+-E_-)/\Del$ on the phase torus at
  $\tc=\Del$, $\Gamma=0.3\,\Del$  for three gate configurations.
  (a)~Resonant ($\varepsilon_1=\varepsilon_2=0$).  The dashed white
  diagonal $\ph_1=\ph_2$ is an exact nodal line where $E_{\rm gap}=0$,
  enforced by dot-exchange symmetry.
  (b)~Equal detuning ($\varepsilon_1=\varepsilon_2=\Del$), the gap is
  finite everywhere. Here, no nodal line exists.
  (c)~Opposite detuning ($\varepsilon_1=-\varepsilon_2=\Del$).  The
  diagonal nodal line is visible and due to the particle--hole antisymmetry.
  (d) Andreev bound energy states $E_\pm(\pi,\pi)$ vs $\tc/\Del$ at
  $|\varepsilon|=\Del$. Same-sign detuning plotted in blue. 
  $E_\pm=|\varepsilon\pm\tc|$, with $E_-$ closing at the $0$--$\pi$
  boundary $\tc=\varepsilon$ is indicated with the dotted vertical line. Opposite-sign detuning are plotted in red. $E_\pm=\sqrt{\varepsilon^2+\tc^2}$, always gapped. The
  gray dotted line describes the resonant case $E_\pm=\tc$.}
  \label{fig:ABS}
\end{figure*}

Figure~\ref{fig:ABS}(a)--(c) summarises the three regimes, showing
$(E_+-E_-)/\Del$ over the full torus. In the resonant and
opposite-detuning cases the diagonal $\ph_1=\ph_2$ hosts an exact
dark nodal line for all $\tc$, a direct fingerprint of the two
symmetry mechanisms. For equal nonzero detuning no nodal line exists
and the gap is finite everywhere.

The even-to-odd parity ($0$--$\pi$) transition occurs when $E_-$
touches zero. At the most sensitive point $(\ph_1,\ph_2)=(\pi,\pi)$
both induced gaps vanish simultaneously, $D_1=D_2=\R=0$, and
Eq.~\eqref{eq:secular} reduces to
\begin{equation}
  \bigl(E^2-\varepsilon_1^2\bigr)\bigl(E^2-\varepsilon_2^2\bigr)
  -2\tc^2\bigl(E^2+\varepsilon_1\varepsilon_2\bigr)+\tc^4=0.
  \label{eq:secular_pipi}
\end{equation}
For same-sign detuning $\varepsilon_1=\varepsilon_2\equiv\varepsilon$
this gives $E_\pm=|\varepsilon\pm\tc|$. Setting $E_-=0$ yields the
exact gate-controlled $0$--$\pi$ phase boundary
\begin{equation}
  \varepsilon^*(\tc) = \tc,
  \label{eq:boundary}
\end{equation}
with unit slope set entirely by the algebraic structure at $(\pi,\pi)$.
Coulomb repulsion (not included here) is required to drive the full
$\pi$-phase in which $E_-$ changes sign. In the non-interacting
model the boundary marks where $E_-$ vanishes. For opposite-sign
detuning, Eq.~\eqref{eq:secular_pipi} 
gives $E_+=E_-=\sqrt{\varepsilon^2+\tc^2}$ for all $\tc$. The gap
never closes and the even-parity ground state is protected regardless
of the detuning magnitude. Figure~\ref{fig:ABS}(d) confirms this
picture. Same-sign detuning drives $E_-\to0$ as $\tc\to\varepsilon$,
while opposite-sign detuning maintains a finite gap
$\sqrt{\varepsilon^2+\tc^2}$ throughout.

\section{Josephson currents and nonlocal transconductance}
\label{sec:transport}
The exact spectrum~\eqref{eq:Epm_general} makes the series DQD an
ideal platform for studying Josephson transport on $\Ttwo$,
where $\varphi_1$ and $\varphi_2$ play the role of quasi-momenta on a
synthetic Brillouin zone~\cite{Riwar2016}. In the even-parity singlet
ground state no quasiparticles are excited, and the zero-temperature
ground-state energy is the sum of the two negative BdG
eigenvalues~\cite{Beenakker1991,Furusaki1991},
\begin{equation}
  E_{\rm gs}(\varphi_1,\varphi_2)
  = -E_+(\varphi_1,\varphi_2) - E_-(\varphi_1,\varphi_2).
  \label{eq:Egs}
\end{equation}
The supercurrent in junction $k\in\{1,2\}$ follows from
\begin{equation}
  I_k(\varphi_1,\varphi_2)
  = \frac{2e}{\hbar}\frac{\partial E_{\rm gs}}{\partial\varphi_k}
  = -\frac{e}{\hbar}\sum_{\nu=\pm}
      \mathrm{sgn}(E_\nu)\,\frac{1}{E_\nu}
      \frac{\partial E_\nu^2}{\partial\varphi_k},
  \label{eq:Ik}
\end{equation}
where the second equality uses the chain rule
$\partial_{\varphi_k} E_\nu = (2E_\nu)^{-1}\partial_{\varphi_k}
E_\nu^2$. Differentiating Eq.~\eqref{eq:Epm_general} gives
\begin{equation}
\begin{split}
  \frac{\partial E_{\pm}^2}{\partial\varphi_k}
  &= \frac{1}{2}\frac{\partial D_k}{\partial\varphi_k} \\
  &\pm \frac{1}{2\sqrt{\D}}
     \Bigl[
       (D_k - D_{k'})\frac{\partial D_k}{\partial\varphi_k}
       + 2t_c^2\!\Bigl(
           \frac{\partial D_k}{\partial\varphi_k}
           - 2\frac{\partial \R}{\partial\varphi_k}
         \Bigr)
     \Bigr],
\end{split}
  \label{eq:dE2}
\end{equation}
with $k'\neq k$. The first line is the single-dot contribution
(identical to the $t_c=0$ result) whereas the second is the molecular
correction, which couples the two junctions through $t_c$ and $\R$ and
enters with opposite signs for $E_+$ and $E_-$. The derivative
$\partial D_k/\partial\varphi_k$ depends only on dot $k$ and vanishes
at $\varphi_k=0$ or $\varphi_k=\pi$, while
$\partial \R/\partial\varphi_k$ mixes both phases through the
$\sin(\varphi_1-\varphi_2)$ term. This asymmetry is the microscopic
origin of the non-factorizability of $I_k(\varphi_1,\varphi_2)$.

At $t_c=0$ the two currents reduce to independent single-dot forms,
$I_k = I^k_{\rm c}\sin\varphi_k$, with
$I^k_{\rm c}=(2e/\hbar)\Gamma_{Lk}\Gamma_{Rk}/|\Delta_k(\varphi_k)|$,
and charge is conserved within each junction, so that the current
flowing from lead $L_k$ into dot $k$ equals minus the current flowing
from lead $R_k$ into dot $k$, both being identified with the single
Josephson current $I_k$. 
Once $t_c\neq 0$, the cross-coupling $\R$ (Eq.~\eqref{eq:R})
introduces a dependence of $E_{\rm gs}$ on the individual lead phases
$\phi_{Lk}$, $\phi_{Rk}$ beyond the junction phases
$\varphi_k = \phi_{Lk}-\phi_{Rk}$, through inter-junction
combinations such as $\phi_{L1}-\phi_{L2}$ or equivalently
$\phi_{R1}-\phi_{R2}$ that cannot be absorbed into $\varphi_1$ and
$\varphi_2$ alone. As a result, the currents through the two
leads of junction $k$ are no longer equal and opposite, and their
imbalance
\begin{equation}
  \delta I_1 \equiv I_{L1} + I_{R1}
  = \frac{2e}{\hbar}\frac{\partial\Egs}{\partial\chi} = -\delta I_2
  \label{eq:imbalance}
\end{equation}
flows from dot~1 to dot~2 through the interdot link and returns
through the loop that joins the right leads. It is carried by crossed-Andreev quartet processes in which a Cooper
pair entering through $L_1$ splits coherently across the interdot
hopping and exits through $L_2$. We emphasise that
this is a four-fermion \emph{quartet} process intrinsic to an
all-superconducting circuit---with no normal-metal reservoir
involved---rather than the conventional two-terminal crossed Andreev
reflection that splits a Cooper pair into two normal leads. The same
family of higher-order, all-superconducting multiterminal processes
has been studied very extensively for related double-quantum-dot and multiterminal
Josephson bijunctions \cite{Melin2004,Feinberg2015}. The $t_c^2$
scaling reflects the two interdot hoppings required to complete such
a process. As a direct
consequence, $I_1(\varphi_1,\varphi_2)\neq -I_2(\varphi_1,\varphi_2)$,
and the DQD acts as a phase-controlled Cooper-pair current splitter.
This current requires $\chi$ to be fixed by the loop. If $\chi$ is
free, the minimisation of $\Egs$ imposes
$\partial\Egs/\partial\chi=0$ and the splitter current vanishes
(Appendix~\ref{app:chi}).

\begin{figure*}[t]
  \centering
  \includegraphics[width=\textwidth]{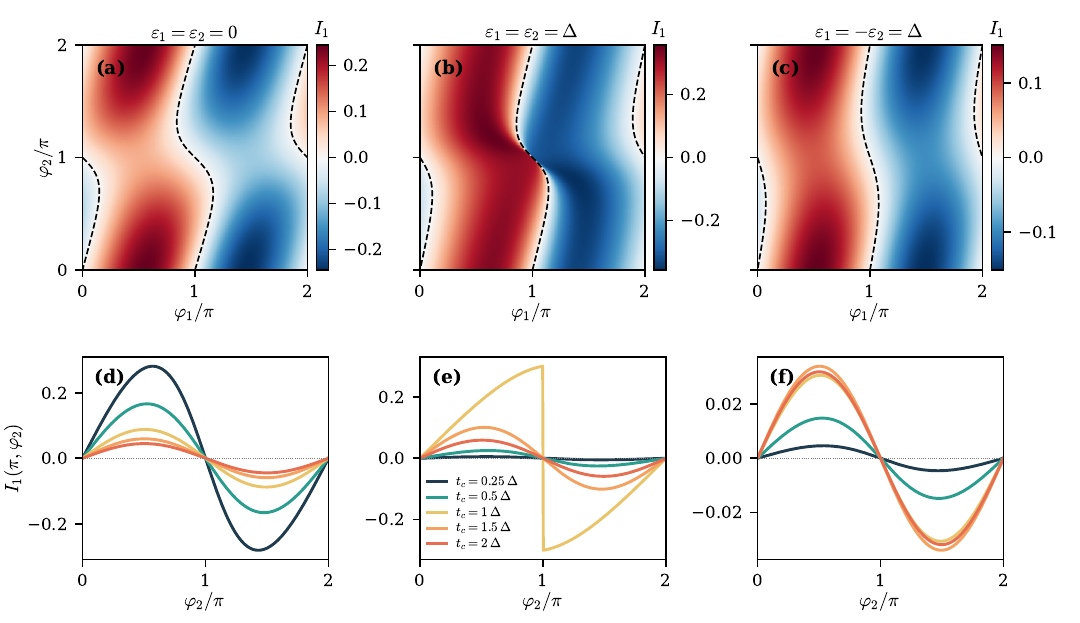}
  \caption{Josephson current $I_1(\ph_1,\ph_2)$ in units
  of $e\Del/\hbar$ at $\tc=\Del$ for the three gate configurations in the upper row as indicated. The dashed black line in (a)---(c) indicates the zero-current contour. The progressive tilt of
  the contour for equal detuning (b) measures the interdot coupling
  $\tc^2$.
  The lower row illustrates the pure nonlocal signal $I_1(\ph_1=\pi,\ph_2)$ for five
  values of $\tc/\Del=\{0.25,0.5,1,1.5,2\}$ (from light to dark solid lines). At
  $\ph_1=\pi$ the local single-junction contribution vanishes and
  $I_1$ is driven solely by the cross-phase coupling $\R$.  
  Parameters: $\Gamma=0.3\,\Del$.}
  \label{fig:I1}
\end{figure*}

The behavior of the Josephson current at QD 1 versus the two superconducting phases is illustrated in Fig.~\ref{fig:I1}. The three dot level configurations (as indicated) are displayed in Fig.~\ref{fig:I1}(a)-(c).  All figures shown a black dashed-line contour that marks $I_1=0$. For an uncoupled DQD the zero-contour current curve consists of a perfect vertical line at $\ph_1=\pi$. However, a
tilted zero-current contour curve is observed [Fig.~\ref{fig:I1}(a)-(c)] because the cross-phase coupling $\R(\ph_1,\ph_2)$, proportional to  $\tc^2$, mixes the two superconducting phases.  The tilt is therefore a
direct, phase-unresolved measure of interdot hybridisation. 

The Josephson current at junction 1, in the resonant level case as shown in Fig.~\ref{fig:I1}(a) exhibits an 
antisymmetric pattern about the point $(\pi,\pi)$, as enforced by
time-reversal symmetry. For equal
nonzero detuning corresponding to Fig.~\ref{fig:I1}(b), the current amplitude increases and the
zero contour shifts further off vertical, because $\varepsilon=\Del$
moves the ABS energies away from the particle-hole symmetric point,
enhancing the nonlocal response. For opposite-sign detuning as illustrated in Fig.~\ref{fig:I1}(c), the amplitude is reduced, as the two detunings are
symmetrically placed around the particle-hole symmetric point and
their contributions to $\partial\R/\partial\ph_1$ partially
compensate.

We show a line-cut of the Josephson current 
 at junction 1 in Fig.~\ref{fig:I1}(d)--(f) for the indicated double dot level positions. The
$I_1(\ph_1=\pi,\ph_2)$ is plotted for five values of
$\tc/\Del\in\{0.25,0.5,1.0,1.5,2.0\}$. Remarkably, for $\ph_1=\pi$ the
single-junction contribution vanishes exactly,
$\partial D_1/\partial\ph_1$ (for $\ph_1=\pi$) 
leaving only the term proportional to $\partial\R/\partial\ph_1$ in Eq.~\eqref{eq:dE2}.
Any nonzero $I_1(\pi,\ph_2)$ is generated entirely by the
cross-phase coupling and is thus a background-free, purely
nonlocal probe of interdot hybridisation, identically zero at
$\tc=0$. For the resonant case, $\varepsilon_1=\varepsilon_2=0$ in, Fig.~\ref{fig:I1}(d), $I_1(\ph_1=\pi,\ph_2)$ exhibits a nearly sinusoidal dependence with
$\ph_2$, reflecting
$\partial\R/\partial\ph_1 \propto-\Gamma^2\sin\ph_2$.
Counterintuitively, the amplitude decreases with $\tc$ because the factor
$1/E_-$ appearing in  Eq.~\eqref{eq:dE2} that diverges as $\tc\to 0$,
amplifying the nonlocal response at small coupling. In Fig.~\ref{fig:I1}(e) corresponding to the same-sign detuning regime, the curves are smooth except for the yellow
curve ($\tc=\Del$), which shows a sharp feature at $\ph_2=\pi$.
This is a signature of the gate-controlled
$0$--$\pi$ transition. At $\tc=\varepsilon$  the gap closes at
$(\pi,\pi)$, and then $E_-\to0$, yielding a sharp $I-\ph_1$ characteristic.  For any
$\tc\neq\varepsilon$ the gap $E_-=|\varepsilon-\tc|\neq0$ remains
finite and the current-phase relation for the junction 1 becomes smooth. Finally, the opposite-sign detuning regime is shown in Fig.~\ref{fig:I1}(f), here the signal is an
order of magnitude smaller and grows smoothly with $\tc$, because
the gap $E_\pm=\sqrt{\varepsilon^2+\tc^2}$ never closes. We highlight that the $0$--$\pi$ transition is accessible
only through same-sign detuning, while opposite-sign detuning protects
the even-parity ground state at all $\tc$. 

The non-factorizability of the supercurrent is directly quantified
by the nonlocal Josephson transconductance
\begin{equation}
  G_{12}(\ph_1,\ph_2) \equiv \frac{\partial I_1}{\partial\ph_2}
  = \frac{2e}{\hbar}\frac{\partial^2\Egs}{\partial\ph_1\partial\ph_2}.
  \label{eq:G12_def}
\end{equation}
$G_{12}$ measures how a small AC phase modulation
$\delta\ph_2(\omega_0)$ at junction~2 induces a coherent current
response $\delta I_1=G_{12}\,\delta\ph_2(\omega_0)$ at junction~1
with no direct electrical connection. It vanishes identically at
$\tc=0$ and is therefore a background-free probe of interdot
hybridisation, growing as $\tc^2$ for detuned dots.

\begin{figure*}[t]
  \centering
  \includegraphics[width=\textwidth]{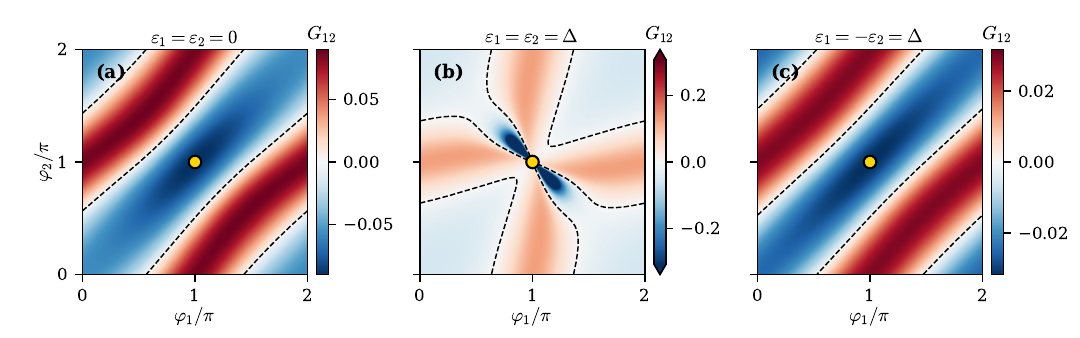}
  \caption{Nonlocal Josephson transconductance
  $G_{12}=\partial I_1/\partial\ph_2$ over $\Ttwo$ at $\tc=\Del$
  for the three gate configurations of Fig.~\ref{fig:I1}.
  (a)~Resonant ($\varepsilon_1=\varepsilon_2=0$),
  (b)~equal detuning ($\varepsilon_1=\varepsilon_2=\Del$),
  (c)~opposite detuning ($\varepsilon_1=-\varepsilon_2=\Del$).
  Red/blue: positive/negative. Dashed line: zero contour, and gold dot is 
  the point $(\pi,\pi)$ where the ABS gap $\Egap=2\tc$ is minimised
  and $G_{12}$ peaks. Each panel has its own colour scale.
  Parameters: $\Gamma=0.3\,\Del$.}
  \label{fig:G12}
\end{figure*}

Figure~\ref{fig:G12} shows $G_{12}(\ph_1,\ph_2)$ at $\tc=\Del$ for
the same three gate configurations as the upper row of
Fig.~\ref{fig:I1}. In all cases the signal organises into two
parallel ridges of alternating sign running diagonally along
$\ph_1\approx\ph_2$, the sign reversal reflects the change of the
energy denominator as the occupied and unoccupied branches exchange
across the avoided-crossing locus $D_1(\ph_1)=D_2(\ph_2)$, and the
signal peaks near $(\pi,\pi)$ where $\Egap=2\tc$ is minimised. In
the resonant case shown in Fig.~\ref{fig:G12}(a) the pattern is concentrated near
$(\pi,\pi)$ with a moderate amplitude. For equal nonzero detuning depicted in Fig.~\ref{fig:G12}(b)
$G_{12}$ is strongly enhanced and a sharp divergence
develops at $(\pi,\pi)$ at $\tc=\varepsilon=\Del$ where the system sits
exactly at the $0$--$\pi$ phase boundary. Here,
the gap closes, and $G_{12}$ diverges as $\Egap^{-1}$. The opposite-sign detuning is shown in Fig.~\ref{fig:G12}(c), here $G_{12}$
is reduced and the structure is more uniform, because the
two detunings partially cancel the interdot response and the gap
 remains finite throughout $\Ttwo$.
The constraint $\int_{\Ttwo}G_{12}\,d\ph_1\,d\ph_2=0$ ensures the
positive and negative contributions always balance regardless of the
gate configuration.

The supercurrent vector $\mathbf{I}=(I_1,I_2)=(2e/\hbar)\nabla_\ph\Egs$
is an exact gradient on $\Ttwo$, so it is irrotational,
$\partial_{\ph_2}I_1-\partial_{\ph_1}I_2=0$. The topology of the
streamline field is therefore determined entirely by the
critical-point structure of $\Egs(\ph_1,\ph_2)$. At a stagnation
point $\mathbf{I}=\mathbf{0}$ the direction of the current is
undefined. Tracing a small closed loop around such a point, the
current direction sweeps out a closed path on the unit circle, and
the integer $n$ counting how many times that path winds around the
circle is the winding number of the stagnation
point~\cite{Kosterlitz1973,Berezinskii1972,Mermin1979}. For a
minimum of $\Egs$ the current points radially outward. Going once
counterclockwise around the minimum, the current direction also
rotates counterclockwise by $2\pi$, giving $n=+1$. For a maximum
the current points radially inward, reversing all arrows does not
change the sense of the rotation, so the current direction again
advances by $+2\pi$ and $n=+1$. For a saddle point the current
reverses along two perpendicular axes as one encircles it, giving
a net clockwise rotation and hence $n=-1$. Points with $n=+1$ are
called vortices and those with $n=-1$ anti-vortices, in direct
analogy with topological defects in two-dimensional superfluids
and the XY model~\cite{Kosterlitz1973,Berezinskii1972}. 

\begin{figure*}[t]
  \centering
  \includegraphics[width=\textwidth]{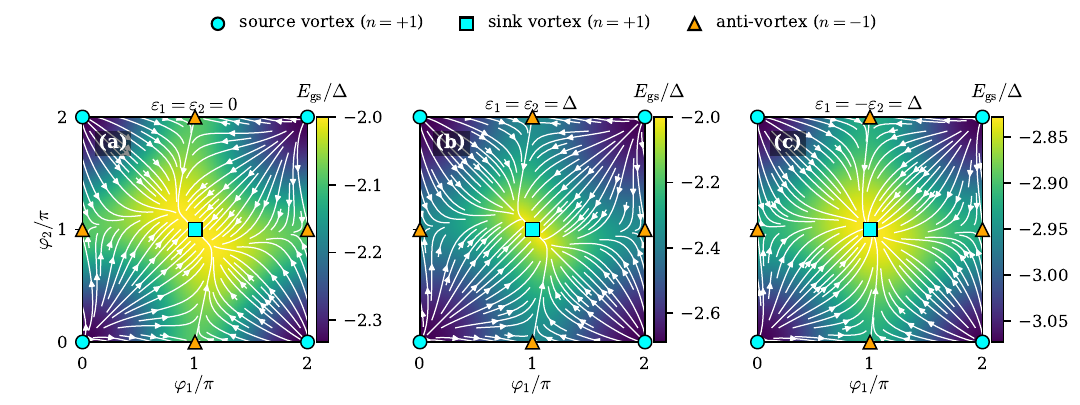}
  \caption{Current streamlines $(I_1,I_2)=(2e/\hbar)\nabla_\ph\Egs$
  on $\Ttwo$ at $\tc=\Del$ for the three gate configurations of
  Fig.~\ref{fig:G12}.
  (a)~Resonant ($\varepsilon_1=\varepsilon_2=0$),
  (b)~equal detuning ($\varepsilon_1=\varepsilon_2=\Del$),
  (c)~opposite detuning ($\varepsilon_1=-\varepsilon_2=\Del$).
  Background: ground-state energy $\Egs(\ph_1,\ph_2)/\Del$
  (viridis colourmap). Stagnation points are identified by
  overlaid markers: cyan circle, source vortex ($n=+1$) at $(0,0)$;
  cyan square, sink vortex ($n=+1$) at $(\pi,\pi)$; orange triangles,
  anti-vortices ($n=-1$) at $(\pi,0)$ and $(0,\pi)$.
  In panel~(b) the system is at the $0$--$\pi$ boundary
  ($\tc=\varepsilon=\Del$) and the streamlines concentrate sharply
  at the sink, consistent with the divergence of $G_{12}$ in
  Fig.~\ref{fig:G12}(b).
  Parameters: $\Gamma=0.3\,\Del$.}
  \label{fig:streamlines}
\end{figure*}

From the exact spectrum, $\Egs$ has four stagnation
points for the resonant configuration: the global minimum at $(0,0)$
(source vortex, $n=+1$), the local maximum at $(\pi,\pi)$ (sink
vortex, $n=+1$), and two saddle points at $(\pi,0)$ and $(0,\pi)$
(anti-vortices, $n=-1$). Notice that the Poincar\'e--Hopf theorem
on $\Ttwo$, whose Euler characteristic vanishes, requires the total
winding to vanish~\cite{Milnor1965}, $(+1)+(+1)+(-1)+(-1)=0$, which is
exactly satisfied. The same four-point topology persists for all
three gate configurations shown in Fig.~\ref{fig:streamlines}.

The topological four-point structure is unchanged across all
panels. Time-reversal symmetry, $\Egs(\ph_1,\ph_2)=\Egs(-\ph_1,-\ph_2)$,
pins the four stagnation points to $(0,0)$, $(\pi,0)$, $(0,\pi)$ and
$(\pi,\pi)$ for any parameters, so they cannot move or merge. Gate
tuning toward the $0$--$\pi$ boundary $\varepsilon^*(\tc)=\tc$ drives
$\Egap\to0$ at $(\pi,\pi)$, where the maximum of $\Egs$ becomes a
conical peak and $|G_{12}|$ diverges, while the winding numbers of the
four points remain unchanged. These signatures are accessible
experimentally via lock-in measurement of $G_{12}$ as a function
of gate voltage and via phase-biased transport mapping of the
current vector field~\cite{Matsuo2023,Haxell2023}.

The vortex pattern discussed above is a ground-state property within a
fixed fermion-parity sector. Parity-conserving excitations cost at
least $2E_-$ and are suppressed at low temperature, whereas
quasiparticle poisoning into the odd-parity branch, which has its own
current-phase relation, would cause a slow lock-in measurement to probe
a parity-averaged current field. Since this averaged field is still
smooth on $\Ttwo$ and time-reversal symmetric, the Poincar\'e--Hopf
constraint on the total winding remains valid and the stagnation
points stay at the same four positions. A quantitative analysis of
poisoning rates is left for future work.

\section{Conclusions}
\label{sec:conclusions}
We have introduced the four-terminal series DQD as a minimal, exactly
solvable realisation of the Andreev molecule on the
synthetic phase torus $\Ttwo=[0,2\pi)^2$. The exact ABS spectrum
identifies three qualitatively distinct gate-voltage regimes.
Resonant dots ($\varepsilon_1=\varepsilon_2=0$) and opposite-detuned
dots ($\varepsilon_1=-\varepsilon_2$) each support an exact nodal line
pinned to the diagonal $\ph_1=\ph_2$ of $\Ttwo$, enforced by
dot-exchange symmetry and particle--hole antisymmetry respectively.
Equal nonzero detuning ($\varepsilon_1=\varepsilon_2\neq0$) instead
gaps the entire torus, with no symmetry-protected degeneracy.
At the most sensitive phase-space point $(\pi,\pi)$, same-sign
detuning yields the exact $0$--$\pi$ phase boundary
$\varepsilon^*(\tc)=\tc$, while opposite-sign detuning gives a
protected gap $\sqrt{\varepsilon^2+\tc^2}$ that never closes.

The non-factorizable Josephson currents encode both local and
remote-phase control. At $\ph_1=\pi$ the single-junction contribution
vanishes exactly, leaving a background-free purely nonlocal signal
that grows as $\tc^2$ for detuned dots and becomes discontinuous at
$\tc=\varepsilon$, a direct,
one-shot experimental fingerprint of the $0$--$\pi$ boundary.
The nonlocal transconductance $G_{12}=\partial I_1/\partial\ph_2$
encodes the same non-factorizability as a measurable ac signal,
it vanishes at $\tc=0$, peaks near $(\pi,\pi)$ where the ABS gap
is minimised, and diverges at the $0$--$\pi$ boundary, providing a
complementary gate-voltage-resolved probe of interdot hybridisation.
The current vector field on $\Ttwo$ hosts a source and sink vortex
($n=+1$) and two saddle anti-vortices ($n=-1$), pinned by
time-reversal symmetry. At the $0$--$\pi$ boundary the sink becomes a
conical peak of the ground-state energy, observable as a divergence of
$G_{12}$. The $0$--$\pi$ boundary and the nonlocal signal at
$\ph_1=\pi$ hold for any value of the third phase $\chi$, whereas the
nodal lines are specific to $\chi=0$ and the Cooper-pair splitter
current requires a loop that fixes $\chi$ (Appendix~\ref{app:chi}). All predicted phenomenology is
directly accessible in existing double quantum dot Josephson
platforms~\cite{Matsuo2023,Haxell2023}.

Finally, electron-electron interactions have been neglected in 
our description. The exact
nodal lines of Eqs.~\eqref{eq:diag_zero} and~\eqref{eq:diag_opposite}
rely on the particle--hole symmetry of the non-interacting
Hamiltonian. A finite on-dot repulsion generally would break this
symmetry, except at the interacting particle--hole symmetric point,
so we would expect the nodal lines to be smoothed into avoided crossings
rather than to disappear outright. Additionally, the vortex structure should be
comparatively even more robust, since the Poincar\'e--Hopf theorem
constrains only the total winding number, a count left unchanged by
smooth deformations that create no new stagnation points. A fully
interacting treatment, e.g.\ via the numerical renormalisation group,
is left for future work. Coulomb repulsion was included for this
geometry in Ref.~\cite{Teshler2023}.

\appendix

\section{Derivation of the secular equation}
\label{app:secular}

The ABS poles follow from $\det[\hat G_{12}^r(E)^{-1}]=0$ using the
Schur complement of the block matrix~\eqref{eq:G12inv}:
\begin{equation}
  \det[\hat G_{12}^r]^{-1}
  = \det\hat A_1\cdot
    \det\bigl[\hat A_2-\tc^2\hat\tau_z\hat A_1^{-1}\hat\tau_z\bigr].
  \label{eq:schur}
\end{equation}
Since $\hat\tau_z=\mathrm{diag}(1,-1)$, we have
$\hat\tau_z\hat A_i^{-1}\hat\tau_z=
(\det\hat A_i)^{-1}\hat\tau_z\,\mathrm{adj}(\hat A_i)\,\hat\tau_z$.
For the $2\times2$ matrix~\eqref{eq:Ai} the adjugate is
$\mathrm{adj}(\hat A_1)=
[[-(\varepsilon_1+E),\Dt_1],[\Dt_1^*,\varepsilon_1-E]]$,
and applying $\hat\tau_z(\cdot)\hat\tau_z$ reverses all off-diagonal
signs and the $(1,1)$ element:
\begin{equation}
  \tc^2\hat\tau_z\hat A_1^{-1}\hat\tau_z
  = \frac{\tc^2}{\lambda_1(E)}
    \begin{pmatrix}
      -(\varepsilon_1+E) & -\Dt_1\\
      -\Dt_1^*           & \varepsilon_1-E
    \end{pmatrix}.
  \label{eq:TAT}
\end{equation}
Expanding $\det[\hat A_2-\tc^2\hat\tau_z\hat A_1^{-1}\hat\tau_z]$,
multiplying by $\lambda_1=\det\hat A_1$, and collecting powers of
$E^2$ yields the secular polynomial~\eqref{eq:secular} with cross-phase
coupling $\R=\mathrm{Re}[\Dt_1\Dt_2^*]$, which becomes
$\R=\mathrm{Re}[\Dt_1\Dt_2^*e^{i\chi}]$ for a finite third phase. Setting $\varepsilon_i=0$
eliminates all odd-$E$ terms, reducing the quartic to the
quadratic~\eqref{eq:quadratic} with $B=D_1+D_2+2\tc^2$ and
$C=D_1D_2+2\tc^2\R+\tc^4$. The discriminant
$\D=(D_1-D_2)^2+4\tc^2(D_1+D_2-2\R)\geq0$ follows from
$D_1+D_2-2\R=|\Dt_1-\Dt_2|^2\geq0$,
guaranteeing real ABS energies throughout $\Ttwo$. The discriminant
vanishes along the diagonal $\ph_1=\ph_2$ for symmetric coupling and $\chi=0$, in
agreement with Eq.~\eqref{eq:diag_zero}, and is strictly positive
everywhere else.

\section{Role of the third phase $\chi$}
\label{app:chi}
In this appendix we discuss the third gauge-invariant phase. For arbitrary $\chi$
the derivation of Appendix~\ref{app:secular} goes through unchanged
once the induced pairing of dot~2 is replaced by
$\Dt_2e^{-i\chi}$. The diagonal entries $D_1$ and $D_2$ do not depend
on $\chi$, and only the cross-phase coupling changes,
\begin{equation}
  \R(\ph_1,\ph_2,\chi)=\mathrm{Re}\bigl[\Dt_1\Dt_2^*e^{i\chi}\bigr].
  \label{eq:Rchi}
\end{equation}
Equations~\eqref{eq:secular}--\eqref{eq:Epm_general} therefore hold
for any $\chi$ with $\R$ given by Eq.~\eqref{eq:Rchi}. We have checked
this closed form against direct diagonalisation of the
$4\times4$ Bogoliubov--de~Gennes Hamiltonian at random points of the
full three-dimensional phase space and for random gate voltages,
finding agreement to machine precision. Three consequences follow.

First, at $(\pi,\pi)$ both induced gaps vanish, so $\R=0$ for every
$\chi$. Equation~\eqref{eq:secular_pipi}, the $0$--$\pi$ boundary
$\varepsilon^*(\tc)=\tc$ and the protected gap
$\sqrt{\varepsilon^2+\tc^2}$ for opposite detuning are therefore
independent of the flux. In the same way, the local term
$\partial D_1/\partial\ph_1$ vanishes at $\ph_1=\pi$ for any $\chi$,
so the nonlocal signal of Figs.~\ref{fig:I1}(d)--\ref{fig:I1}(f)
remains background free at finite flux. This result connects directly with
Ref.~\cite{Teshler2023}, where $\chi$ corresponds, up to a sign, to the
third phase used there. For equal detuning and $\chi\neq0$ the lower
branch $E_-$ vanishes somewhere on $\Ttwo$ whenever
$|\varepsilon|\leq\tc\leq\sqrt{\varepsilon^2+4\Gamma^2\sin^2(\chi/2)}$,
as we have verified numerically. This window coincides with the
topologically nontrivial region found in Ref.~\cite{Teshler2023} for
symmetric couplings. At $\chi=0$ the window collapses to the single
line $\tc=|\varepsilon|$, which is the exact $0$--$\pi$ boundary of
Eq.~\eqref{eq:boundary}. The boundary obtained here is therefore the
flux-free edge of the topological phase diagram of the full
three-dimensional phase space.

\begin{figure*}[t]
  \centering
  \includegraphics[width=\textwidth]{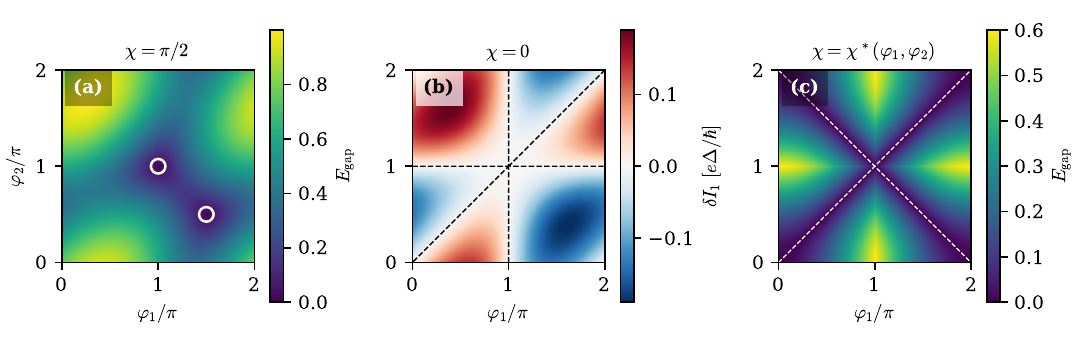}
  \caption{Role of the third phase for resonant dots
  ($\varepsilon_1=\varepsilon_2=0$), $\tc=\Del$ and
  $\Gamma=0.3\,\Del$. (a) Gap $E_{\rm gap}$ at $\chi=\pi/2$.
  The nodal line of Fig.~\ref{fig:ABS}(a) has shrunk to the two
  points $(\pi,\pi)$ and $(2\pi-\chi,\chi)=(3\pi/2,\pi/2)$ marked by
  white circles.
  (b) Interdot current $\delta I_1=(2e/\hbar)\partial\Egs/\partial\chi$
  at $\chi=0$ in units of $e\Del/\hbar$, which the loop joining $R_1$
  and $R_2$ must carry to keep $\chi=0$. The dashed line is the zero
  contour. (c) Gap $E_{\rm gap}$ when $\chi$ is not fixed and
  relaxes to $\chi^*(\ph_1,\ph_2)$. The interdot current then vanishes
  and the branches are degenerate along both diagonals (dashed
  lines).}
  \label{fig:chi}
\end{figure*}

Second, the nodal lines of Eqs.~\eqref{eq:diag_zero}
and~\eqref{eq:diag_opposite} are properties of the
time-reversal-invariant plane. For resonant dots the two branches are
degenerate only where $D_1=D_2$ and, in addition,
$\Dt_1=\Dt_2e^{-i\chi}$. For symmetric couplings and $\chi\neq0$ this
condition is met at the two isolated points $(\pi,\pi)$ and
$(2\pi-\chi,\chi)$ rather than along the whole diagonal.
Figure~\ref{fig:chi}(a) illustrates this for $\chi=\pi/2$. The same
happens for opposite detuning. The diagonal degeneracy of
Sec.~\ref{sec:spectrum} thus requires both the symmetries discussed
there and $\chi=0$, whereas the $0$--$\pi$ physics at $(\pi,\pi)$
does not depend on the flux.

Third, the splitter current requires the loop.
Figure~\ref{fig:chi}(b) shows $\delta I_1$ of
Eq.~\eqref{eq:imbalance} at $\chi=0$. It vanishes on the diagonal and
at the four time-reversal-invariant points and reaches about
$0.19\,e\Del/\hbar$ for $\tc=\Del$ and $\Gamma=0.3\,\Del$, which is
comparable to the local supercurrent of Fig.~\ref{fig:I1}(a). Keeping
$\chi=0$ therefore requires the loop to carry this current. If the
right leads are not joined by a loop, $\chi$ is not fixed and relaxes
to the value $\chi^*$ that minimises $\Egs$. We find that this
minimum is reached when the induced pairings of the two dots are in
phase, $\chi^*=\arg\Dt_2-\arg\Dt_1$, so that
$\R=|\Dt_1||\Dt_2|$. At this point $\partial\Egs/\partial\chi=0$, the
interdot current vanishes and no Cooper-pair splitter current flows.
The Andreev spectrum of each dot nevertheless still depends on the
phase of the other through $|\Dt_1|$ and $|\Dt_2|$, so the remote
phase control of the Andreev molecule survives. In this regime the
spectrum depends only on $|\Dt_1|$ and $|\Dt_2|$, and for resonant
dots the two branches are degenerate whenever $|\Dt_1|=|\Dt_2|$, that
is along both diagonals $\ph_1=\pm\ph_2$ [Fig.~\ref{fig:chi}(c)]. For
a loop of finite geometric inductance $\chi$ lies between these two
limits.

\begin{acknowledgments}
K.W.K. acknowledges financial support from the Basic Science Research Program through the National Research Foundation of Korea (NRF) funded by the Ministry of Education (No. RS-2025-00521598) and the Korean Government (MSIT) (No. 2020R1A5A1016518).  R.L acknowledges support by the Spanish State Research Agency (MCIN/AEI/10.13039/501100011033) and FEDER (UE) under Grant No. PID2023-151975NB-I00.
\end{acknowledgments}

\bibliographystyle{apsrev4-2}
\nocite{apsrev42Control}
\bibliography{andreev_molecule}

\begin{thebibliography}{60}
\bibitem [{not()}]{notaA}%
  \BibitemOpen
  \href@noop {} {}\bibinfo {note} {In the absence of a superconducting loop
  linking $R_1$ and $R_2$ the phase $\chi$ is not fixed externally and relaxes
  to the value that minimises the ground-state energy. A complex $t_c$ is gauge
  equivalent to a phase difference between the right leads, so that only the
  combination $\chi=\varphi_{R1}-\varphi_{R2}-2\arg t_c$ enters the spectrum.
  Its role is analysed in Appendix~\ref{app:chi}.}\BibitemShut {Stop}%
\end{thebibliography}

\end{document}